\documentclass[sigconf,nonacm]{acmart}
\usepackage[utf8]{inputenc}
\usepackage[english]{babel}
\usepackage{graphicx}
\usepackage{multirow}

\makeatletter\let\hyxmp@parse@acmart\relax\makeatother

\begin{document}

\title{HPIC: A High Performance Instruction Cache for RISC-V manycores}

\author{Joaquín Borràs-Sarsa\textsuperscript{1,2},
  Neiel Leyva\textsuperscript{1,3},
  Raimon Casanova\textsuperscript{2},
  Lluc Alvarez\textsuperscript{1}}
\affiliation{%
  \institution{\textsuperscript{1}Barcelona Supercomputing Center (BSC), Barcelona, Spain\\
    \textsuperscript{2}Universitat Autònoma de Barcelona (UAB), Bellaterra, Spain\\
    \textsuperscript{3}Universitat Politècnica de Catalunya (UPC), Barcelona, Spain}
  \country{}}
\renewcommand{\shortauthors}{Joaquín Borràs-Sarsa, Neiel Leyva, Raimon Casanova, and Lluc Alvarez}

\begin{abstract}
Today's compute power requirements forced Europe to seek for alternatives like RISC-V to avoid relying on foreign industries. Nevertheless, the only option to equal its industrial competitors capabilities is by manycore configurations. This is where OpenPiton with its up to 64 Ki cores/chip scalability takes the spotlight. Nevertheless, OpenPiton's instruction cache is a simple model that can be optimized. Thus, the objective of this work is to explain the implementation, verification, synthesis and analysis of a newer instruction cache called HPIC. The HPIC keeps the same interfaces and compatibility as its predecessor.
This HPIC achieves a geometric mean speedup of 1.06x on extra-large benchmarks after adding a prefetch module. Its logic is redistributed into 4 stages that allows to increase its frequency up to 2.3 GHz in 7nm technology while maintaining a 2-cycle hit latency.
\end{abstract}

\keywords{RISC-V, OpenPiton, DVINO, Cache Hierarchy, Instruction Cache, HPC.}

\maketitle
\pagestyle{plain}
\hypersetup{pdfcreator={LaTeX}, pdfauthor={Joaquín Borràs-Sarsa, Neiel Leyva, Raimon Casanova, Lluc Alvarez}}

\section{Introduction}

As modern society relies more and more on technology, the computing necessities swells with it, thus giving power to whoever is able to fulfill these demands. Traditionally, Europe has never focused on developing and manufacturing high-performance processors, being North America and Asia the main suppliers of such computing technologies. 
For this reason, in recent years, Europe is encouraging the development of high-performance processors to both avoid the technological dependency on external countries or companies and to train future professionals in this domain.

Also in the last years, the emergence of the RISC-V open Instruction Set Architecture (ISA) has eased the development of new computer architectures and processors by eliminating licensing fees of legacy ISAs such as ARM or x86. In the RISC-V ecosystem, many academic initiatives have started developing processors for High-Performance Computing (HPC), such as the Sargantana~\cite{doblas23}, Lagarto Ka~\cite{lagartoKa}, and Lagarto OX cores developed at BSC,
the CVA6~\cite{cva6} core developed at ETH Zurich University, or
the Berkeley Out of Order Machine (BOOM)~\cite{zhao2020sonicboom} core developed at the University of California Berkeley. Similarly, the industrial sector has also started developing RISC-V processors, such as the Veyron v2~\cite{VentanaMicro_2024} core developed by Ventana or the Avispado and Atrevido cores from Semidynamics~\cite{semidynamics}.

OpenPiton~\cite{OpenPiton} has received a lot of attention as a development platform for creating HPC manycore processors based on RISC-V cores. Among other benefits, OpenPiton is open source, easy to use, highly scalable and configurable (up to 65536 cores/chip), it is easily synthesizable to FPGA and ASIC, and it provides a large test suite.

Because of the relatively short lifetime of the RISC-V ecosystem, the performance of the RISC-V processors is still lower than its competitors like ARM or x86 architectures. To achieve similar computational capabilities, many efforts are being made to develop new cores and memory hierarchies that enhance its predecessors performance.

The main goal of this work is to design and develop the High Performance Instruction Cache (HPIC), an instruction cache for high performance RISC-V processors. An instruction cache (iCache from now on) is a memory, smaller but faster than the L2 cache, used to provide faster the instructions that are recurrently requested by the core, therefore saving up time during the execution~\cite{patterson-henessy}. The presented HPIC contains all the characteristics that make an iCache adequate for HPC, including a prefetcher module that reduces the number of cache misses and, thus, the CPU idle time when requesting instructions~\cite{smith78}, and a 4-stage pipelined design that allows the HPIC to perform at a very high clock frequency, up to 2.3GHz in post-synthesis 7nm.

\section{State of the Art}

To properly set the state of art, it is important to differentiate between academic architectures and industrial ones, as the former are usually less complicated and less powerful than the latter. On the first category we find RISC-V processors like the Berkeley Out of Order Machine (BOOM), CVA6 or Ibex, while on the second we find the RISC-V Ventana Veyron v2, x86 architectures like Intel Alder Lake P, or Arm architectures such as the Neoverse V2 core used in Nvidia's Grace CPU and AWS Graviton4. Table~\ref{tab:sota} summarizes the main characteristics of the instruction caches found in these processors.
Note that the parameters that are not publicly available are marked with "-" and the designs that present configurable iCache sizes are marked with "*".

\begin{table}[t]
    \scriptsize
    \begin{center}
    \begin{tabular}{|c|c|c|c|c|c|}
        \hline
        Processor & iCache & \multirow{2}{*}{Assoc} & Block & Num & Pre- \\
        Name & size & & size & stages & fetch\\ \hline
        BOOM~\cite{zhao2020sonicboom} & 32 KiB & 8 & 64 B & 2 & No \\ \hline
        CVA6~\cite{cva6} & 16 KiB* & 4 & 16 B & 2 & No \\ \hline
        Ibex~\cite{ibex_icache_doc} & 4 KiB* & 2 & 8 B & 2 & Yes \\ \hline
        Intel Alder Lake P~\cite{SoA_IntelAlderLake} & 32 KiB & 8 & 64 B & 4 & Yes \\ \hline
        AMD Zen-2~\cite{SoA_Zen2} & 32 KiB & 8 & 64 B & - & Yes \\ \hline
        Intel Cascade SP~\cite{SoA_x86} & 32 KiB & 8 & 64 B & 4 & Yes \\ \hline
        Arm Neoverse V2~\cite{neoverse_v2_trm} & 64 KiB & 4 & 64 B & - & Yes \\ \hline
    \end{tabular}
    \vspace{0.15cm}
    \caption{Characteristics of state-of-the-art high-performance iCaches.}
    \label{tab:sota}
    \end{center}
\end{table}

Due to the nature of the CPU pipelines, high-performance iCaches provide larger benefits in complex out-of-order cores than in simpler in-order cores. Thus, in complex cores with deep speculative pipelines and sophisticated branch predictors, where the maximum performance is seek, we find more advanced and complex iCaches. 
In order to illustrate this, in Table~\ref{tab:sota} we can see that the less complicated academic RISC-V architectures like CVA6 or BOOM have simpler iCaches, with two stages and no prefetcher, except for the Ibex core that has an iCache with a prefetch engine.
On the other hand, we find that consumer-grade architectures like Intel's Alder Lake and AMD Zen-2 have L1 iCaches of a similar capacity and associativity (32 KiB, 8-way), but they use larger 64 B blocks, more pipeline stages, which allows reaching a higher frequency, and they incorporate prefetchers.
Lastly, on server and data-center oriented architectures like Intel's Cascade Lake SP or the Arm Neoverse V2 (used by AWS Graviton4 and Nvidia's Grace CPU), the L1 iCaches range from 32 KiB to 64 KiB, also use 64 B blocks and incorporate prefetchers. In the case of the Neoverse V2, the branch predictor itself acts as the iCache prefetcher.

\section{Motivation}

\begin{figure}[t]
    \centering
    \includegraphics[width=\columnwidth]{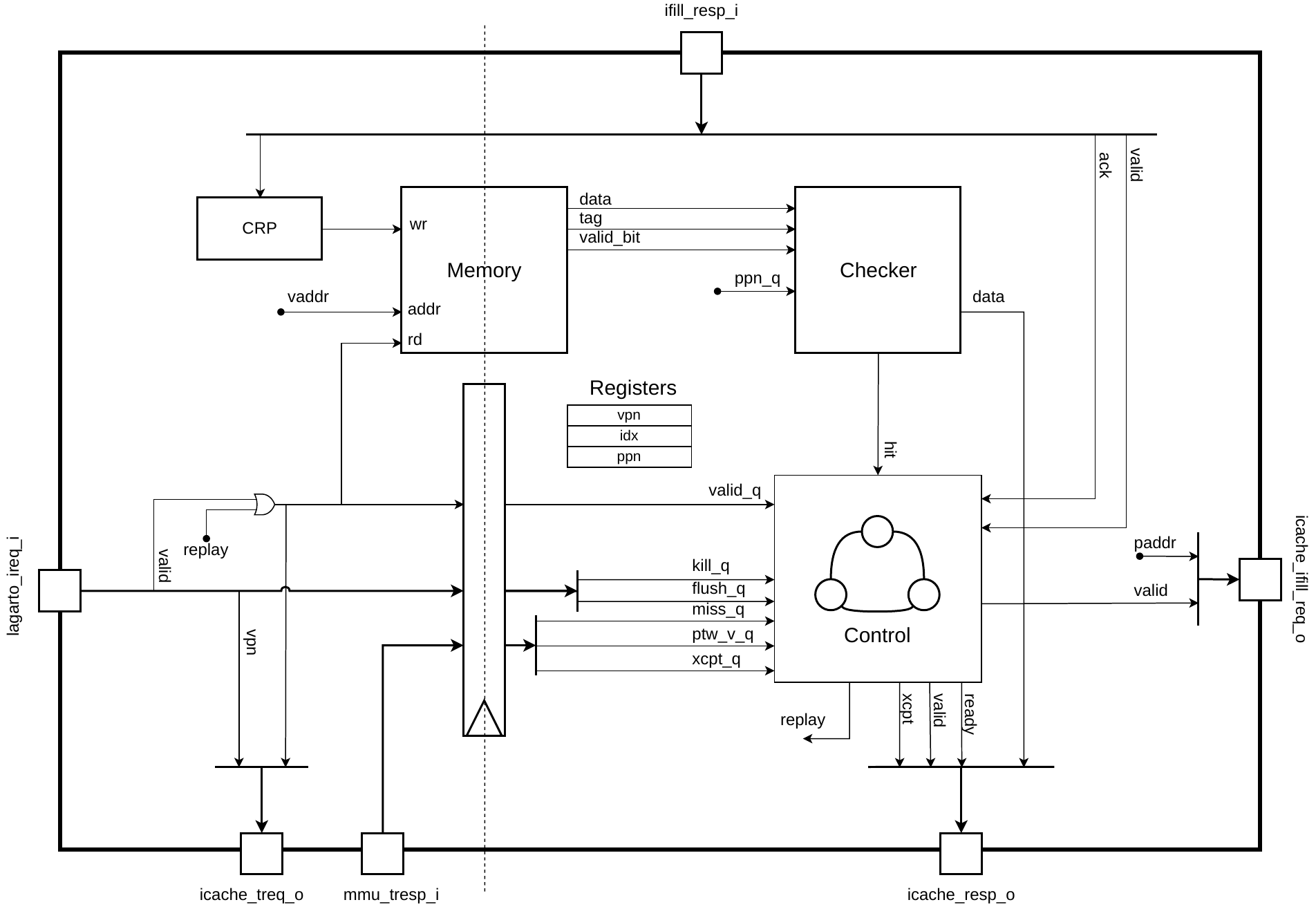}
    \vspace{-0.6cm}
    \caption{Architecture of the OpenPiton iCache.}
    \label{fig:openpiton_icache}
    \vspace{-0.35cm}
\end{figure}

The iCache that is nowadays embedded into the cores developed by the BSC is the original OpenPiton~\cite{OpenPiton} iCache, shown in Figure~\ref{fig:openpiton_icache}. The iCache of OpenPiton is a two-stage iCache without prefetcher, which limits the potential of using this cache in high performance manycore systems.

On the one hand, having all the logic divided between only two stages might result in critical paths and timing violations in processors that run at high frequency. To this end, re-designing the iCache so that its logic is split in more stages can drastically improve its maximum frequency.

On the other hand, the lack of prefetcher is a big limitation for HPC. The addition of a prefetcher can result in a performance enhancement due to reducing the number of cache misses by requesting instruction blocks before the core does, effectively overlapping computation and memory access time and, thus, avoiding CPU idle time\cite{smith78}.

The main motivation of this project is to design a new high performance iCache based on the one of OpenPiton. In particular, the aim of the project is to design, develop, prototype, verify, and evaluate the High Performance Instruction Cache (HPIC), a new improved iCache based on the OpenPiton design that can be used in high performance manycores developed at BSC.

\section{HPIC: High Performance Instruction Cache}

This section explains the design of the HPIC, including its hardware environment, its internal architecture, and its interfaces. Regarding the main characteristics, the HPIC has a configurable cache size (default 16KiB), a configurable associativity (default 4 way), a configurable cache block size (default 64 Bytes), a 4-staged pipeline, a 2 cycle hit-latency, 2 in-flight requests, a 2nd degree on-miss pseudo-tagged prefetcher~\cite{smith78}, it supports sv39 paging, and it uses a next-invalid-line + pseudo-random replacement policy.

\subsection{Hardware Environment of the HPIC}

The HPIC serves as the L1 instruction cache of the DVINO core and is integrated into an optimized version of the OpenPiton cache hierarchy~\cite{leyva2023}. To this end, we connect the HPIC to the core and to the higher levels of the cache hierarchy as shown in Figure~\ref{fig:integration}.

\subsubsection{OpenPiton Cache Hierarchy}

\begin{figure}[t]
    \centering
    \includegraphics[width=\linewidth]{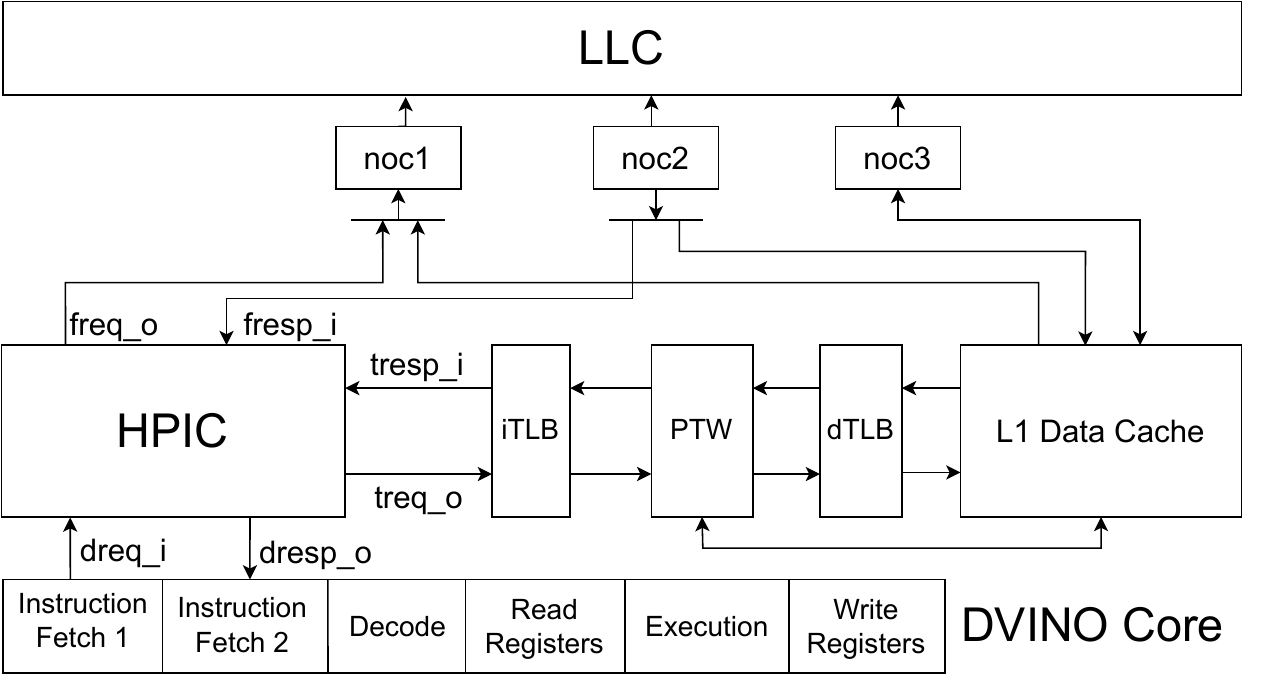}
    \vspace{-0.6cm}
    \caption{Connection of the HPIC to the DVINO core and to the OpenPiton cache hierarchy.}
    \label{fig:integration}
    \vspace{-0.7cm}
\end{figure}

The cache hierarchy of OpenPiton~\cite{OpenPiton} consists of a first level of independent and private instruction and data caches with their corresponding Translation Lookaside Buffers (TLBs) for instructions and data, a private upper cache level called L1.5 cache, and a shared Last Level Cache (LLC). In OpenPiton the L1.5 is merely used as a glue logic to connect the L1 data cache to LLC via the Network On Chip (NoC), thus it does not store any data. For this reason, recent work~\cite{leyva2023} has eliminated the L1.5 cache so, currently, the L1 iCache and dCache connect directly to the LLC as shown in Figure~\ref{fig:integration}. Three NoCs are used to handle the communication between the LLC and the L1 instruction and data caches:

\begin{itemize}
    \item NoC1 routes the fill requests of the lower cache levels (L1 instruction and data caches) to the LLC.
    \item NoC2 routes the LLC responses to the requests done by the lower level caches.
    \item NoC3 is in charge of all the invalidation communication. This NoC does not interact with the HPIC as the invalidation of instruction blocks is not supported in OpenPiton. Currently, upon instruction block invalidations, the whole iCache has to be flushed.
\end{itemize}

For the virtual-to-physical memory translation, the iCache communicates with the instruction TLB, which is connected to the Page Table Walker (PTW).

\subsubsection{DVINO Core}

The DVINO (Drac Vector IN-Order) \cite{dvino2022} core is a 5-stage single-issue in-order core with a 2-lane Vector Processing Unit (VPU). The DVINO pipeline has the following stages: Instruction Fetch 1, Instruction Fetch 2, Instruction Decode, Read Registers, Execution and Write Registers.

\subsubsection{iCache Interface}

The iCache interface is a combinational block that connects the core to the L1 iCache. This interface handles the requests and responses between these two elements and, importantly, it truncates the 64 Byte blocks used in the HPIC into the 4 Byte instruction blocks requested by the core. Note that, although this combinational logic is not shown in Figure~\ref{fig:integration}, it is still important to take it into account because of the potential time delay that it introduces, which can affect the critical path.

\subsection{Architecture of the HPIC}
\begin{figure*}[t]
    \centering
    \includegraphics[width=\textwidth]{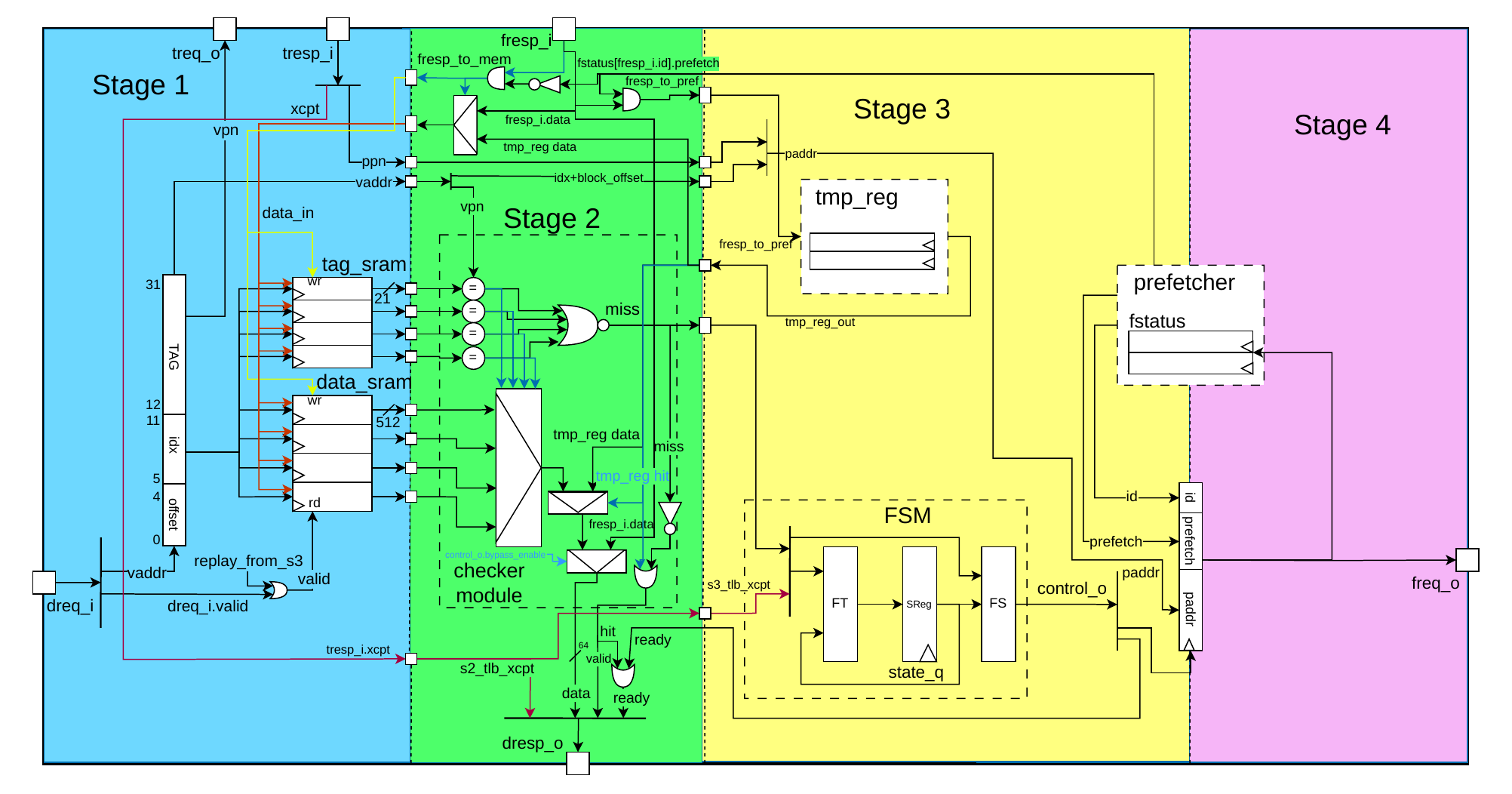}
    \vspace{-0.8cm}
    \caption{General schematic of the HPIC divided by stages.}
    \label{fig:HPIC_stages}
    \vspace{-0.4cm}
\end{figure*}

The HPIC is composed of four different stages. The first stage stores and accesses the data of the iCache, stored in the SRAMs. The output is forwarded to the second stage where the hit/miss is detected and the response to the core is sent, depending on the hit/miss output. The third stage controls the HPIC by means of a Finite State Machine (FSM) and generates the fill requests that are sent to the upper levels of the cache hierarchy in the fourth stage. An scheme of the HPIC with its 4 stages is shown in Figure~\ref{fig:HPIC_stages}.

The first stage is composed of the TAG and DATA SRAMs, the replacement unit, and the ports for the TLB communication. This stage is in charge of communicating with the TLB in order to translate the tag and reading the contents of the appropriate index in both the TAG and DATA SRAMs before forwarding them to the second stage. Also, when writing a block in the SRAM, the replacement unit is in charge of choosing which way to write, following a next invalid line + pseudo-random replacement policy. The way that the SRAMs are accessed is the following: based on the index of the data request, the corresponding line in each of the 4 ways is selected. The tags stored in the 4 ways are sent to the second stage to determine cache hits and misses.

The second stage contains the checker module, where cache hits or misses are detected and the correct way is selected.
To this end, the 4 tags read in the first stage are compared with the tag of the cache access and, in case that any of the tags from the ways matches the requested tag, a hit is detected. If the opposite occurs, the miss procedure takes place.
The placement (or replacement when necessary) of the data is as follows: if there is any available entry on any way for the index of the block, it is stored in there. If there is no free entry on any way but there is at least one way with an invalid block on the specific entry, it will be stored on that way, expelling the invalid block from the cache. If there is no free entry nor invalid line, it will select a random way in which the new block will be stored, expelling the previous block on that way \cite{associativity89}.
The second stage also contains the bypass module, which avoids replaying the missed instruction request in order to get it delivered to the core, saving up to two cycles for each petition that has caused DMISS.

The third stage contains the FSM module that handles the states of the HPIC based on the hit/miss output from the second stage and the requests to the upper cache levels. The FSM is explained in detail in the next subsection. The third stage also contains the temporary registers and the prefetcher module, which also hosts the fstatus registers (also known as Miss Status Holding Registers (MSHRs)) that store the information of the in-flight requests.

The fourth stage does not contain any actual hardware, but it is important to note that the register between the third and the fourth stage is a set-reset register that ensures the data sent to the NoC1 does not change during the transmission until the NoC acknowledgement arrives.

\begin{figure}[t]
    \centering
    \includegraphics[width=\linewidth]{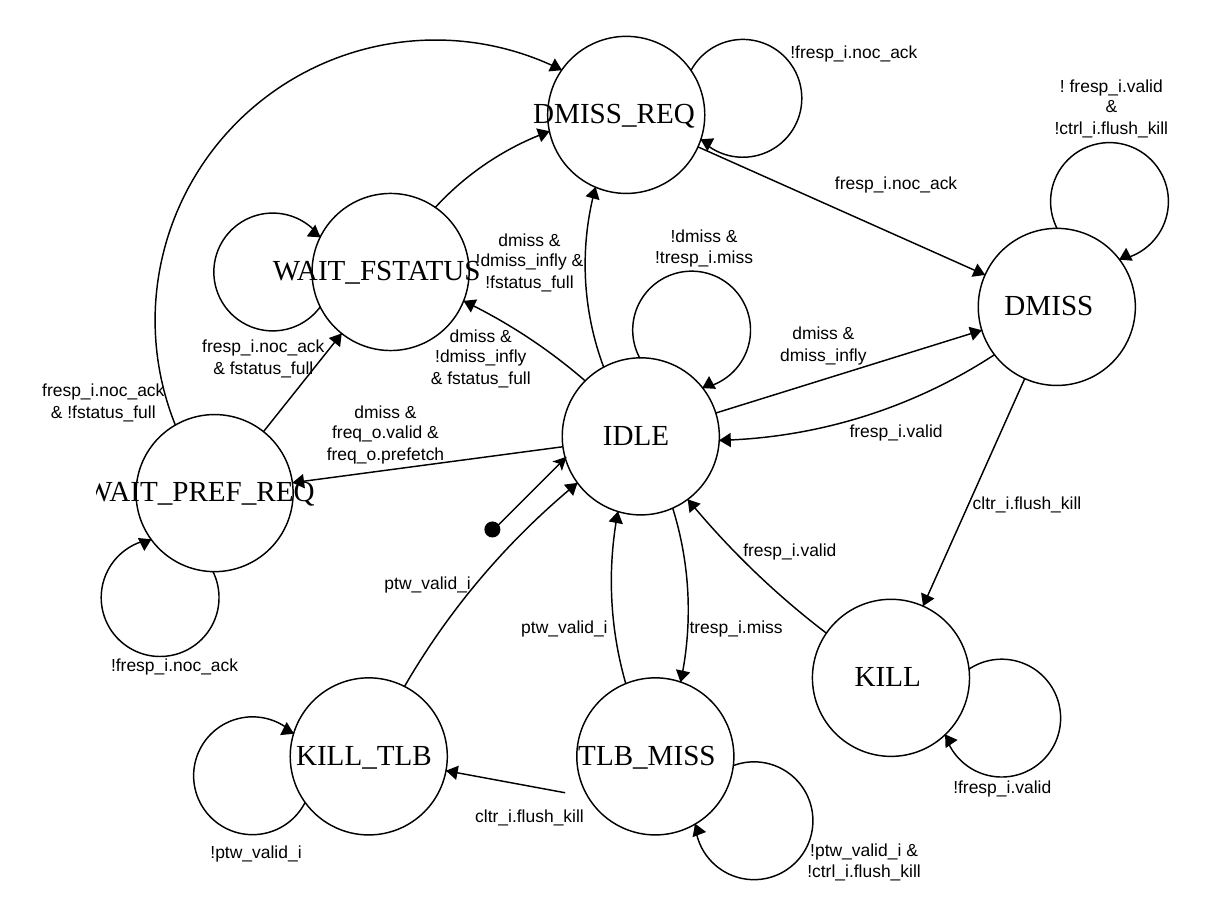}
    \vspace{-0.8cm}
    \caption{Finite State Machine of the HPIC.}
    \label{fig:HPIC_FSM}
    \vspace{-0.15cm}
\end{figure}

\subsection{Finite State Machine and Procedures}

The FSM that controls the HPIC is shown in Figure~\ref{fig:HPIC_FSM}. Next we explain each state and their associated procedures.

\subsubsection{IDLE}

This is the default state used to serve data hits. When a miss happens the state transitions from IDLE to the rest of states (depending on the case) except KILL.

The data HIT process takes place when the core requests an instruction from a block that is stored in the cache, so it sends a translate petition to the TLB that is answered in the same cycle and, still on the first stage, we read the TAG SRAM and the DATA SRAM. Every signal is registered before getting to the second stage, where we compare the output of all the TAG SRAM's ways with the requested tag and the valid bit. After gathering this information we can now identify if it is a hit or a miss and select the way of the DATA SRAM output and generate the response to the core (\texttt{dresp\_o} signal in Figure~\ref{fig:HPIC_stages}).

\begin{figure}[t]
    \centering
    \includegraphics[width=\columnwidth]{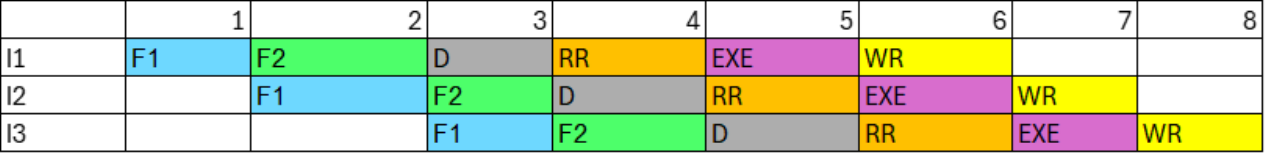}
    \vspace{-0.6cm}
    \caption{Data hit konata-style diagram.}
    \label{fig:konata_hit}
    \vspace{-0.4cm}
\end{figure}

A Konata-style diagram of the behavior of the DVINO core in case of cache hits is depicted in Figure~\ref{fig:konata_hit}, showing that the core never stalls due to instruction fetches.

\subsubsection{DMISS and DMISS\_REQ}

The DMISS and DMISS\_REQ states control the cache misses. In the DMISS state we wait for the response of the miss request, while in the DMISS\_REQ state we wait until the NoC acknowledges the reception of a cache block requested for a cache miss. It is important to note that we can get from IDLE to DMISS without passing through DMISS\_REQ, as it can happen that the address requested by the core is contained inside the fstatus as a prefetch request.

\begin{figure*}[t]
    \centering
    \includegraphics[width=\linewidth]{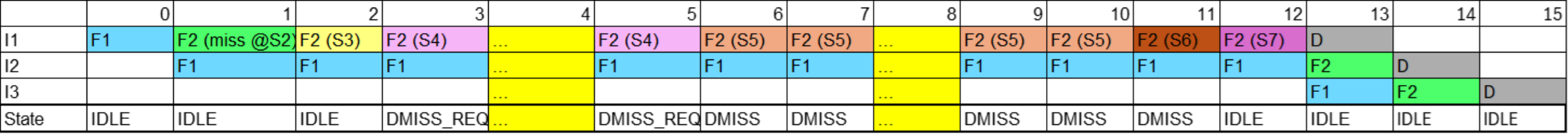}
    \vspace{-0.6cm}
    \caption{Data miss konata-style diagram. Note that the yellow cells indicate an undefined amount of cycles. Although there is a typical number of cycles, the cache hierarchy does not ensure a fixed number of cycles to serve misses.}
    \label{fig:konata_miss}
    \vspace{-0.25cm}
\end{figure*}

A data miss happens when the core requests an instruction from an instruction block that is not stored in the cache. The procedure is the almost same that in the data HIT, but instead in the second stage we detect the miss due to having no tag matching with the requested tag, so the miss is identified and no response is generated. The request information is forwarded to the third stage where the requested tag is compared with the tags stored in the temporary registers, which can arise two scenarios:

1 - The requested instruction is in the temporary registers, so it has been prefetched and we do not need to request it to upper levels of the cache hierarchy. In this case, the FSM transitions to the DMISS state, the instruction block is read from the matching temporary register, it is written in both the TAG and DATA SRAMs, the bypass module is activated to generate the response to the core, and the matching temporary register is cleared.

2 - The requested instruction is not in the temporary registers, therefore the instruction block has not been prefetched, so it needs to be requested to the upper levels of the cache hierarchy. To do that, the FSM transitions to the DMISS\_REQ state and generates the fetch request, which is sent to the NoC in the 4th stage. As soon as the response from the NoC arrives, the FSM transitions to DMISS, the instruction block is written in the TAG and DATA SRAMs and it is bypassed into the response to the core.

Figure~\ref{fig:konata_miss} shows a Konata-style diagram of the behavior of the DVINO core in case of cache misses, with the DMISS and DMISS\_REQ states involved.

\subsubsection{KILL}

We can only access the KILL state when the core sends a kill signal and we are on DMISS. The kill procedure takes place when the core requests an instruction (in most cases predicted by the branch predictor) and later on it turns out to be an incorrect prediction, so the request must be killed. Note that this signal can only occur when a DMISS is in-flight so, when the kill signal gets to the third stage where the FSM is located, it transitions to the KILL state to wait for the miss request and discard it. If we only have prefetch requests in-flight and a kill signal gets to the HPIC, the correct procedure is to invalidate the in-flight prefetch requests and wait until they arrive.

\subsubsection{WAIT\_FSTATUS}

This state is used when a DMISS has been produced but there are no fstatus left, so no more petitions can be handled. This state implies a time penalty that should be avoided by modifying the aggressiveness of the prefetcher.

\subsubsection{WAIT\_PREFETCH\_REQ}

This state only is accessed when a DMISS has been produced but, by the time it gets to the third stage where the FSM is, a prefetch request is being requested. While there is a \(1/num fstatus\) chance that we transition to WAIT\_FSTATUS after this state, this does not imply a significant time penalty.

\subsubsection{TLB\_MISS}

This state is accessed every time that the TLB misses. A miss in the TLB takes place when a virtual-to-physical address translation is requested to the TLB but the information is not stored in any entry of the TLB nor in the PTW. The way it is handled in the HPIC is simply to wait until the TLB MISS is resolved, and transitioning back to IDLE. Note that, when a TLB miss is resolved, the core replays the instruction fetch, so a new request is done to the iCache. It is important to note that this state does not allow the HPIC to send any prefetch petitions, and that the responses that arrive for the prefetch requests are ignored.

\subsubsection{KILL\_TLB}

This state is accessed when the core sends the KILL signal (probably due to a wrong branch-prediction) while in a TLB miss (probably generated by the wrong branch-prediction). The procedure is to wait until the PTW valid bit is active. Note that, in this case, the core will not replay the instruction fetch.

\subsubsection{Flush Mechanism}

The flush mechanism is a special procedure in which the core demands the HPIC to be flushed. This mechanism is not included in the state machine. Instead, when the flush mechanism is triggered, the whole operation of the HPIC is stopped, all the responses coming from the NoC are ignored, the cache is flushed, and the cache operation is resumed from the IDLE state. The cache flush is implemented by writing a 0 in the valid vector inside the TAG SRAM. Note that the flush mechanism is seldom used when some instruction or block of instructions needs to be invalidated (as individual cache line invalidation is not supported), which mainly happens during the boot process of the system, when accessing position-independent functions for the first time, or when instruction memory pages are relocated by the operating system.

\subsection{Prefetching Mechanism}

The prefetch mechanism implemented in the HPIC is a 2nd degree on-miss pseudo-tagged prefetch. This means that the prefetcher requests only when an address generates a DMISS, and the 2nd degree is because it only request a maximum of two blocks ahead of the missing block. The prefetched blocks are stored in a temporary register until they are either requested or flushed (because we detect a bad-prediction has happened), so the SRAMs are only filled with blocks that have generated a DMISS at some point, generating a behaviour like the tagged prefetch mechanism but without the additional bit.

\begin{figure}[t]
    \centering
    \includegraphics[width=\linewidth]{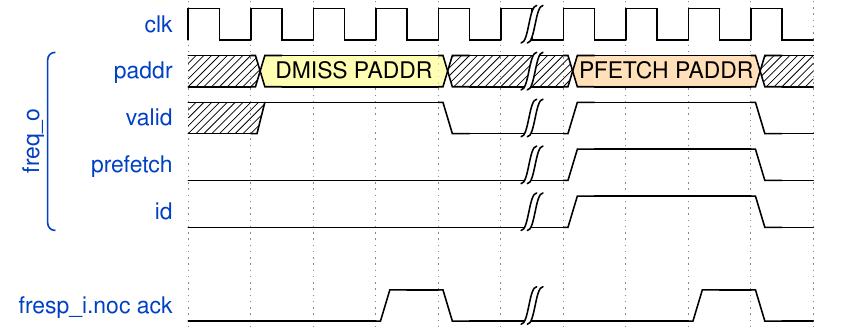}
    \vspace{-0.55cm}
    \caption{Prefetch after DMISS waveform.}
    \label{fig:pf_after_dmiss}
    \vspace{-0.2cm}
\end{figure}

The 2nd degree of the prefetcher works in two steps:

\textbf{Prefetch after DMISS:} We perform a prefetch immediately after a DMISS request (in case the DMISS is not from the last block of the page). The prefetched block is always the next block of the one that has caused the DMISS.
The behaviour of this prefetch is shown in Figure~\ref{fig:pf_after_dmiss}.
Note that only doing this prefetch would be equivalent to a DMISS petition on a cache hierarchy with double the block size.

\begin{figure}[t]
    \centering
    \includegraphics[width=\linewidth]{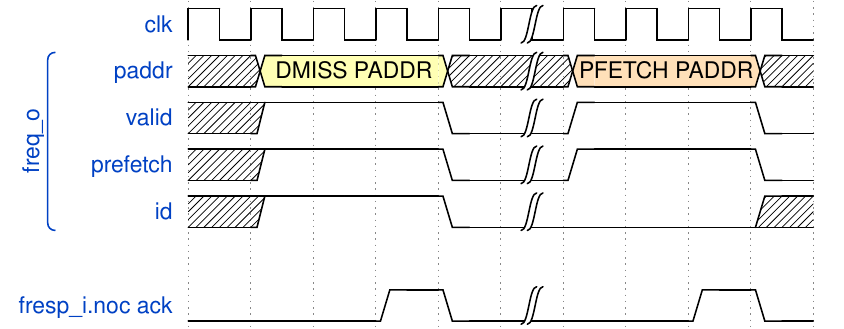}
    \vspace{-0.6cm}
    \caption{Prefetch after prefetch waveform.}
    \label{fig:pf_after_pf}
    \vspace{-0.3cm}
\end{figure}

\textbf{Prefetch after prefetch:} This second prefetch is done right after the prefetch done in the previous step, and the prefetched block is always the next block of the previous prefetch. To make it possible, we must be able to send the prefetch fill request in the IDLE state. The behaviour of this prefetch is shown in Figure~\ref{fig:pf_after_pf}.

It is important to justify the decision for prefetching into temporary registers (also called prefetch buffers in the literature) instead of directly into the SRAMs. This is done in many prefetching schemes, as it avoids polluting the SRAMs with wrongly prefetched blocks. In addition, storing the prefetched blocks directly on the SRAMs requires some additional mechanism to speculatively read the TAG SRAM, which is usually done by cloning the TAG SRAM for the prefetcher specifically. Finally, prefetching into the SRAMs also requires an additional bit in the SRAMs that is set to 1 if the block has been prefetched, and is set to 0 when accessed/requested by the core for the first time.

\subsection{HPIC Communication Protocols}

\subsubsection{Core to HPIC - \texttt{dreq\_i} port}

\begin{figure}[!h]
    \centering
    \includegraphics[width=\linewidth]{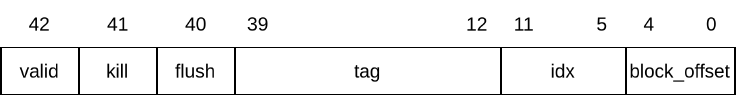}
    \vspace{-0.6cm}
    \caption{Data request structure.}
    \label{fig:dreq_i}
    \vspace{-0.2cm}
\end{figure}

The request from the core is in charge of sending instruction requests, kills and flushes to the HPIC via the \texttt{dreq\_i} port. Its format is shown in Figure~\ref{fig:dreq_i}.

\begin{itemize}
    \item valid: used by the core to indicate when the instruction petition is ready.
    \item vaddr[39:0]: the virtual address of the requested instruction, composed of tag, idx and block\_offset.
    \item kill: indicates when the core wants to kill a petition.
    \item flush: indicates when a flush must be performed in the HPIC.
\end{itemize}

\subsubsection{HPIC to core - \texttt{dresp\_o} port}

\begin{figure}[!h]
    \centering
    \includegraphics[width=\linewidth]{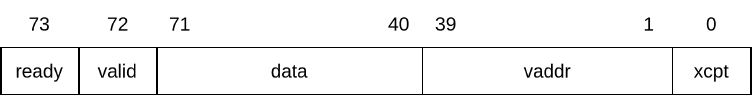}
    \vspace{-0.6cm}
    \caption{Data response structure.}
    \label{fig:dresp_o}
    \vspace{-0.2cm}
\end{figure}

The response from the HPIC is used to deliver the fetched instruction, to inform the core when a TLB exception happens, and to report when the HPIC is ready to handle a new petition. This communication is done via the \texttt{dresp\_o} port with the format shown in Figure~\ref{fig:dresp_o}.

\begin{itemize}
    \item ready: this signal indicates when the iCache is ready to attend a new instruction petition.
    \item valid: this signal indicates when the instruction is ready to be delivered to the core.
    \item data[31:0]: this signals carries the instruction delivered to the core, when valid == 1'b1;
    \item vaddr: this signal delivers the address of the instruction delivered. We only attend one instruction at a time, but as kills can happen, we can end up
    \item xcpt: used by the HPIC to indicate when an exception on PTW has happened.
\end{itemize}

\subsubsection{HPIC to TLB - \texttt{treq\_o} port}

\begin{figure}[!h]
    \centering
    \includegraphics[width=0.9\linewidth]{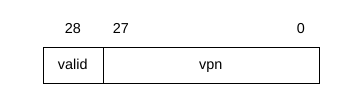}
    \vspace{-0.45cm}
    \caption{TLB translation request structure.}
    \label{fig:treq_o}
    \vspace{-0.2cm}
\end{figure}

The request of the HPIC to TLB is answered in the same cycle in case of hit, and provides the TLB with the requested virtual address in order to get it translated into the physical address.
This communication is done via the \texttt{treq\_o} port with the format shown in Figure~\ref{fig:treq_o}.

\vspace{-0.2cm}

\begin{itemize}
    \item valid: indicates when a virtual address needs to be translated.
    \item vaddr: carries the virtual address to be translated. 
\end{itemize}

\subsubsection{TLB to HPIC - \texttt{tresp\_i} port}

\begin{figure}[!h]
    \centering
    \includegraphics[width=\linewidth]{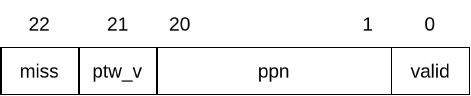}
    \vspace{-0.55cm}
    \caption{TLB translation response structure.}
    \label{fig:tresp_i}
    \vspace{-0.25cm}
\end{figure}

The response from the TLB can both deliver the translated address and inform when an exception has occurred.
This communication is done via the \texttt{tresp\_i} port with the format shown in Figure~\ref{fig:tresp_i}.

\begin{itemize}
    \item valid: indicates when a response is ready so the physical address can be read.
    \item paddr: this field carries the physical address.
    \item miss: this bit is active when a miss on TLB has happened, so that the HPIC handles it until the TLB MISS is resolved.
    \item xcpt: indicates when a PTW exception has occurred.
\end{itemize}

\subsubsection{HPIC to NoC1 - \texttt{freq\_o} port}

\begin{figure}[!h]
    \centering
    \includegraphics[width=\linewidth]{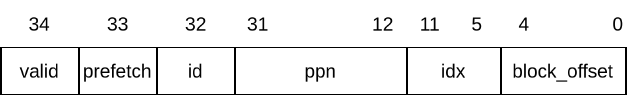}
    \vspace{-0.55cm}
    \caption{Fill request structure.}
    \label{fig:freq_o}
    \vspace{-0.2cm}
\end{figure}

The fill request is the petition of an instruction block from the HPIC to the higher levels of the memory hierarchy.
This communication is done via the \texttt{freq\_o} port with the format shown in Figure~\ref{fig:freq_o}.
This communication requires the values of its fields to be stable until the NoC responses with a single cycle 1'b1 acknowledgement signal via the \texttt{fresp\_i} port.

\begin{itemize}
    \item valid: it is used to indicate to the NoC when a request is ready.
    \item paddr: this field specifies the physical address of the requested instruction block.
    \item id: this array of bits indicates the ID of the request, used to uniquely identify each one, as we can have a parametrized number of requests.
    \item prefetch: this bit indicates if the request is for a prefetched block.
\end{itemize}

\subsubsection{NoC2 to HPIC - \texttt{fresp\_i} port}

\begin{figure}[!h]
    \centering
    \includegraphics[width=\linewidth]{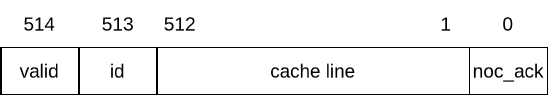}
    \vspace{-0.6cm}
    \caption{Fill response structure.}
    \label{fig:fresp_i}
    \vspace{-0.2cm}
\end{figure}

The fill response from the upper levels of the cache hierarchy carries all the information from the fill response, like the cache line, but also the NoC acknowledge.
This communication is done via the \texttt{fresp\_i} port with the format shown in Figure~\ref{fig:fresp_i}.

\begin{itemize}
    \item valid: this bit indicates when a fill response is ready to be handled.
    \item noc ack: this bit generated by the NoC2 activates during 1 cycle when a fill request has been correctly issued by the upper cache level.
    \item cline: this field carries the data of the instruction block. Stands for cache line. 
    \item id: this field indicates the ID of the petition that triggered the response. It is used to identify the petition
\end{itemize}

\section{Implementation, Verification and Evaluation Methodology}

We have done an RTL implementation of the HPIC in SystemVerilog, checking the implementation of the HPIC along the rest of OpenPiton cache hierarchy and the DVINO core using QuestaSim (a Siemens proprietary RTL simulator) and Verilator (an open source RTL simulator).

For the verification we have used the following tests:

The RISC-V ISA tests, which execute a brief sequence of instructions. These tests present very short execution times, so they are used mainly as quick verification tests. For the same reason, they put very little stress on the HPIC, so they are not suitable for performance analysis.

A set of benchmarks written in C and cross-compiled to RISC-V, which execute from hundreds to thousands of instructions, so they generate more corner cases and situations than the ISA tests and can be used for performance analysis. Nevertheless, the main loop of most of those benchmarks also have a small amount of instructions, therefore the HPIC would not be fullfilled, so the prefetch module is likely to have close to no impact.

The torture tests~\cite{torture-test_ucb-bar}, are randomly generated test with a configurable amount of instructions, from small to extra-large. These tests do not have an specific purpose, as they are generated following a base seed where the user specifies the proportion of memory accesses, branches and arithmetic instructions. This process results in a random pattern of instructions that, in large executions, leads to different behaviours of the system executing it. The extra-large size has a code footprint large enough to stress the iCache significantly, so it can be used for performance analysis.

For debugging the problems identified in the tests we have used the waveform viewer integrated in QuestaSim as well as the GTKWave for the Verilator simulations.

For the evaluation of the HPIC we have executed the benchmarks and the extra-large torture tests on RTL simulations using Verilator, and compared its performance with the original iCache of OpenPiton.

Finally, to obtain the area and power consumption of the HPIC we have used the Cadence GENUS compiler to synthesize the HPIC for an ASIC target with 7nm technology node from TSMC with various frequencies.

\section{Verification}

For the verification of the HPIC we focus on correctness bugs, which are the ones that affect to the output of the execution and are critical to solve because the functionality of the module is the main objective. Finding and fixing performance bugs is left for future work.

Using the ISA tests a large amount of easy-to-solve bugs have been discovered and fixed. Most of these bugs are simple bugs due to wrong connections and other minor issues not directly related to the design of the HPIC (i.e. bits wrongly selected when delivering an instruction or similar).

Then, with the more complex benchmarks and torture tests, we have focused on ensuring the FSM works correctly, with and without prefetcher. Some of the interesting bugs we encountered and fixed along the way are the following:

\textbf{WAIT\_FSTATUS:} If the core requests an address inside a block that is not in the memory it will cause a data miss that propagates to the third stage. Lets assume that the block where the address belongs is not in the temporary registers nor in-flight, but both fstatus are occupied with prefetch requests. Although the prefetch petitions are not valid anymore (as they are considered a miss-prediction), they are in-flight, so it will be responsed by the L2. In the case that we make the request, the new DMISS request will overwrite one of the two prefetch requests in-flight so, when the response arrives, the prefetch response will be mistaken as if it were the data miss one and the execution fails.

\textbf{WAIT\_PREF\_REQ:} If a data miss request arrives at the third stage while a prefetch request is being made (the \texttt{freq\_o.valid} signal is high and the NoC acknowledge has not arrived yet), the data miss request must wait until it is acknowledged by the NoC1 in order to start with it. Not having this state would cause an undefined behaviour as the communication fields would change in the middle of a request. Also, this is not an unusual case as the timing of a new prefetch petition usually lines up with branch-caused data misses on blocks that have caused a data miss.

\textbf{Set-reset s3-s4 register:} This problem is more of a protocol-securing feature than a correctness bug. In order to communicate properly with the NoC1, the request must remain the same until the NoC acknowledge arrives (it can take an undefined amount of cycles, depending on the amount of petitions handled by the NoC1 arbiter). It was detected, when the cycles were more than the usual three, the same petition was saved twice in the fstatus with different IDs, due to a faulty logic that was corrected later. The faulty logic was writing the request into the fstatus in the second cycle of the petition, which produced an ID selector value change and, therefore, the ID of the request changed in the middle of the protocol. The solution was to save it to fstatus when the NoC acknowledge arrived. Nevertheless, the set-reset register introduced in the fourth stage ensures that the request behaviour is always correct.

\textbf{Prefetch bit in fstatus:} Lets assume that a prefetch request with address paddr1 is in-flight when the core requests an instruction inside the block of paddr1. That would mean the prefetch is being useful. As the block is not in the cache, it causes a data miss that propagates to the third stage, where it also causes a miss on the temporary registers (as it has not been responded yet) but it is detected in-flight in the fstatus. The correct procedure then is to change the FSM state from IDLE to DMISS, but only that would not solve the issue as, if the prefetch bit is still set, when the request is finally responded it would be written into the temporary registers instead of the SRAMs. Therefore, splitting the prefetch bit from the fstatus structure is key, as a single bit cannot be individually changed from a register.

\section{Evaluation}

\subsection{ASIC synthesis}
\label{ASICsynth}
The synthesis process consists of three stages: (i) the elaboration, which is the checking of correctness on the RTL code so it is not only functionally correct (it is assumed) but also implementable; (ii) the synthesis itself, which means to translate the RTL code to logic gates and their interconnections (this results in a component netlist); and (iii) the place and route, after which a tape-out can be printed in silicon.

This work only aims to elaborate and synthesize the HPIC design, without the place and route process, as this is more physical-implementation oriented and we do not intend to tape out the HPIC yet. Note that the place and route can cause timing problems depending on how far away the interconnected components are physically placed.

To synthesize the design, many factors must be taken in account, like the technology in which will be implemented, the memory MACROS, the speed of the corners to take in account or the target frequency. For comparison against the OpenPiton iCache, we have synthesized the HPIC and the OpenPiton iCache for a 7nm technology from TSMC and a target frequency of 1.3 GHz. Note that this is the maximum frequency achieved by the OpenPiton iCache.
In order to determine the maximum frequency of the HPIC, we have synthesized it with the same constraints but incrementally increasing the frequency in steps of 0.1 GHz. With this methodology we have determined that the maximum frequency of the HPIC is 2.3 GHz, since the synthesis at 2.4 GHz presents timing violations.

The synthesis tool generates a netlist of all the components and their interconnections. The evaluation is done based on the different output reports that provide information about the number of gates used, the area, the timing of the signals (from which the maximum frequency is calculated) and an estimation of the power consumption.

The SRAMs described in SystemVerilog are just a functional model, therefore not suitable to synthesize nor implement, as the compiler would synthesize them as registers and not SRAM memory blocks. As a result, we define a memory macro instead of the SRAM functional model that, when called by the synthesizer, it infers the proper SRAM module. It is important to mention that the available macros have both the SRAM and the following between-stages register, therefore, on the netlist we directly see the MACRO output on the second stage, and not a register \textit{per-se}.

\begin{table}[t]
    \footnotesize
    \begin{tabular}{|c|c|c|c|c|}
        \hline
        Module & Frequency & Gates & Area [$mm^2$] & Power [mW] \\ \hline
        OpenPiton & 1.3 GHz & 2212 & 0.023135 & 29.36 \\ \hline
        HPIC & 1.3 GHz & 8364 & 0.025597 & 32.05 \\ \hline
        HPIC & 2.3 GHz & 10382 & 0.025925 & 75.81 \\ \hline
    \end{tabular}
    \vspace{0.15cm}
    \caption{Synthesis results of the HPIC and of the original OpenPiton iCache.}
    \label{tbl:synthesis}
    \vspace{-0.8cm}
\end{table}

The synthesis results are shown in the Table~\ref{tbl:synthesis}. The original iCache of OpenPiton can run at a maximum frequency of 1.3 GHz, so we synthesize the HPIC with the same target frequency for a fair comparison of gates, area and power consumption. As we can see, the number of gates on the HPIC is much larger than the OpenPiton iCache, 8364 compared to 2212, but this only causes a small increase in area of 0.002 $mm^2$. This is because most of the area of the HPIC and of the OpenPiton iCache is devoted to the SRAMs.

The critical path returned by the synthesis tool when targetting 2.3 GHz goes from the output of the TAG SRAM MACRO (as explained before, the macro also includes the register from stage 1 to stage 2) to the data response output port.
This parameter also depends on the objective frequency due to multiple optimizations that the synthesis tool does when trying to reach the target frequency. Among those optimizations we can find the usage of different, more high performance oriented, gates, as well as different topologies on the interconnection of those gates.

\subsection{Performance Analysis}

The baseline for the performance analysis is the original iCache from OpenPiton, shown in Figure~\ref{fig:openpiton_icache}. The iCache from OpenPiton has two main differences with the HPIC. First, the OpenPiton iCache has 2 pipeline stages instead of 4. This difference has a very high impact on the maximum frequency that both caches can achieve, as discussed in the previous section, but it does not affect the performance in terms of executed cycles because both caches have a 2-cycle hit latency. The second main difference is that the OpenPiton iCache does not have a prefetch module, which is the main feature added in the HPIC for improving the performance in terms of executed cycles in the RTL simulations.

To measure the performance of the HPIC we compare the simulation cycles with the ones of the OpenPiton iCache. In order to analyze and compare adequately the performance, the simulated programs should have a Region Of Interest (ROI) with a code footprint larger than the size of the iCache. Otherwise, the execution will only encounter what is known as compulsory misses, or misses of blocks that have not been stored on the cache before. If the code footprint is larger than the cache, at each iteration of the ROI the cache lines are replaced and requested on the following iteration, causing what are known as capacity misses. Finally, conflict misses are the ones that happen due to the non-fully-associative condition of the memory, so they are similar to capacity misses but applied only into a single entry where all the ways are full.
The prefetcher of the HPIC aims at minimizing the three types of misses. The benefits of prefetching are more notorious on capacity and conflict misses than on compulsory misses due to the fewer amount of branches inside the ROI, that can be also seen by the inherent sequentiality of the access pattern on instructions inside the ROI. Despite of the reasons exposed before, for a 16KiB HPIC and 4 Byte instructions we need a program of over 4096 instructions inside the ROI only to fill the SRAMs of the HPIC, so a vast RTL simulation time would be needed to correctly benchmark the HPIC. 

\begin{figure}[t]
    \centering
    \includegraphics[width=\linewidth]{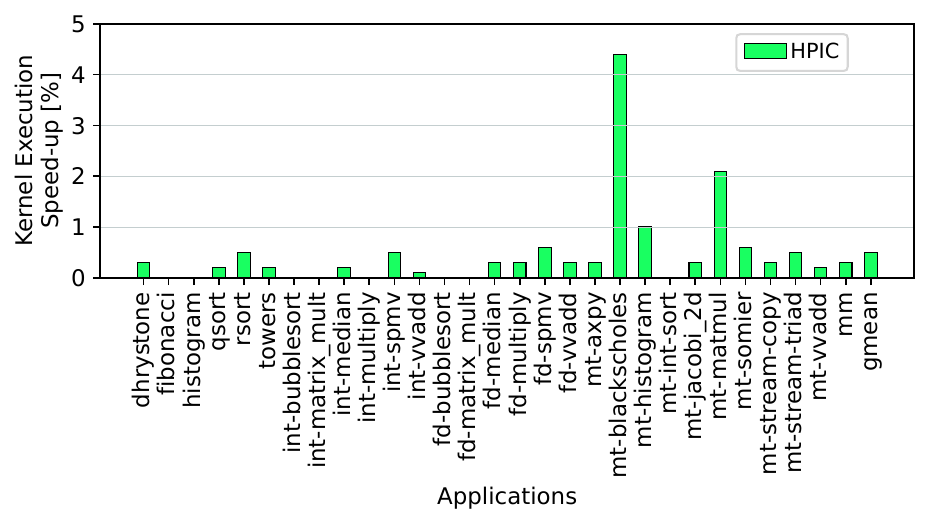}
    \vspace{-0.7cm}
    \caption{Benchmarks execution speedup.}
    \label{fig:bch-speedup}
    \vspace{-0.65cm}
\end{figure}

Figure~\ref{fig:bch-speedup} shows the speedup of the HPIC compared to the OpenPiton iCache on the simulated benchmarks. Results shows very small speedups of 1\% or less in all cases except in 2 benchmarks. This happens because of both the small ROI size and the simple instruction access pattern, so the impact of the prefetcher is negligible.

\begin{figure}[t]
    \centering
    \includegraphics[width=\linewidth]{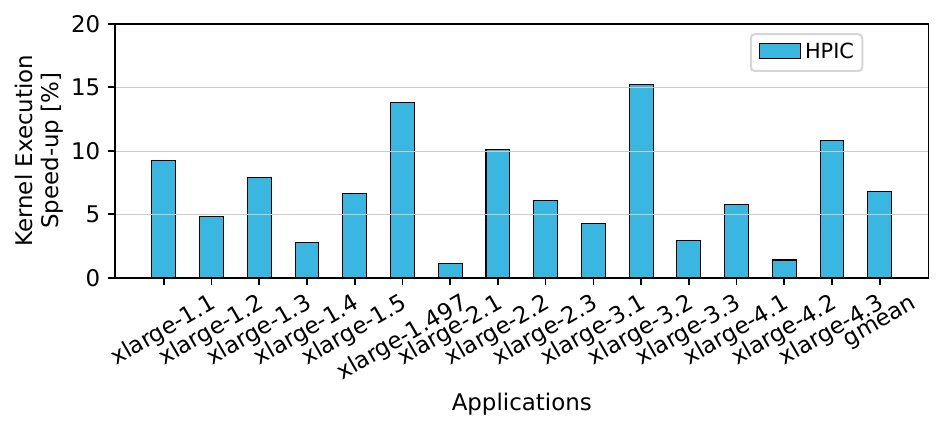}
    \vspace{-0.7cm}
    \caption{Extra-large torture test execution speedup.}
    \label{fig:xl-speedup}
    \vspace{-0.4cm}
\end{figure}

We also use the extra-large torture tests to evaluate the performance of the HPIC. To this end, we execute four different batches of extra-large torture test, each one with the seed configuration indicated in Table~\ref{tbl:perf_analysis_table}.
The nomenclature of the test is xlarge-\allowbreak batch\_\allowbreak number.\allowbreak test\_\allowbreak number.
Figure~\ref{fig:xl-speedup} shows the speedup that the HPIC achieves over the OpenPiton iCache on the simulation of extra-large torture tests. Results with these tests show a larger speedup, up to 15\% in the test 3.1. However, the speedups shows a significant variation, as in some tests the speedup is roughly 1\%. This variance in the performance speedups comes from the inherent randomness of the torture test. Overall, the geometric mean speedup in the extra-large torture tests is of 6\%.

\begin{table}
    \footnotesize
    \begin{tabular}{|c|c|c|c|c|}
        \hline
        Batch no. & Mem. access[\%] & Branches[\%] & ALU[\%] & Total \\ \hline
        1 "Default" &  40 & 40 & 20 & 100\%\\ \hline
        2 & 60 & 30 & 10 & 100\%\\ \hline
        3 & 40 & 50 & 10 & 100\%\\ \hline
        4 & 60 & 30 & 10 & 100\%\\ \hline
    \end{tabular}
    \vspace{0.15cm}
    \caption{Batch configuration of torture tests.}
    \label{tbl:perf_analysis_table}
    \vspace{-0.7cm}
\end{table}

All together, the HPIC provides performance improvements over the OpenPiton iCache in terms of executed cycles, achieving geometric mean speedups of 0.5\% on the benchmarks and of 6\% on the torture tests. In addition, in a 7nm synthesis, the HPIC can reach a frequency of 2.3 GHz while the OpenPiton iCache only reaches 1.3 GHz. The combination of reducing the execution cycles and increasing the frequency can lead to large performance benefits in HPC manycore architectures with complex highly-speculative out-of-order cores.

\section{Conclusions and Future Work}

In this work we have presented HPIC, a high performance instruction cache for HPC manycore systems. The work has consisted on refining the design initially given by the BSC, implementing the HPIC in SystemVerilog, integrating it into OpenPiton with the DVINO core, doing all the verification and debugging efforts, and evaluating its performance, area, power and frequency. The results show that the HPIC is able to reduce the simulated cycles compared to the OpenPiton iCache, and the initial objective of reaching up to 1.5 GHz on the synthesis has been increased up to 2.3 GHz. All this by consuming almost the same area and power at equal frequency.
So, to conclude, we consider that the objectives proposed in the the project have been successfully achieved. Also, on a professional level, I have learnt a lot about computer architecture at a developing stage, hardware design and physical implementation, a knowledge that will be extremely beneficial for my professional future.

For future work, two main aspects of the design of the HPIC can be further improved. The first one consists of connecting the HPIC prefetcher to the Branch Predictor Unit (BPU) of the core. When researching the server architectures of the state of the art, it draw my attention that not only all of them include a prefetcher, but specially that the prefetcher is usually driven by the BPU of the cores, which allows performing more accurate prefetch requests.

The second future work consists of splitting the first pipeline stage into two. This can bring two benefits. First, power consumption can be reduced by only checking the TAG SRAM on the first stage and, with that information, only accessing the correct way when consulting the DATA SRAM in the second stage. Second, the frequency could be further augmented because the larger critical path in the current design could be shortened by adding a register on the second stage. However, this change would require of a 3-staged fetch pipeline on the core side.

\bibliographystyle{ACM-Reference-Format}
\bibliography{biblio}

\end{document}